\documentclass[journal]{IEEEtran}
\usepackage{comment}
\usepackage{amsmath,amssymb,amsfonts,bm}
\usepackage{amsthm}
\usepackage{algorithm}
\usepackage{algpseudocode}
\usepackage{array,booktabs,multirow}
\usepackage[caption=false,font=footnotesize,labelfont=sf,textfont=sf]{subfig}
\usepackage{graphicx}
\usepackage{cite}
\usepackage{url}
\usepackage{graphicx}
\usepackage{tikz}
\usetikzlibrary{arrows.meta}
\usepackage[colorlinks=true, linkcolor=red, citecolor=red, urlcolor=black]{hyperref}
\usepackage{stfloats}
\usepackage{placeins}
\usepackage{booktabs}
\usepackage{tabularx}
\usepackage{array}

\newtheorem{remark}{Remark}
\allowdisplaybreaks

\usepackage{xcolor}
\makeatletter
\renewcommand{\@IEEEfigurecaptionsepspace}{\vskip 2pt\relax}
\makeatother

\begin{document}
	\setlength{\dbltextfloatsep}{8pt plus 2pt minus 2pt}
	
	\hypersetup{
		pdftitle={Environment-Aware Near-Field Channel Estimation in XL-MIMO ISAC Systems: Exploiting Channel Knowledge Maps and Wireless Sensing},
		pdfauthor={Yuan Guo, Siyao Zhang, Yilong Chen, Zixiang Ren, Xianghao Yu, Derrick Wing Kwan Ng, and Jie Xu},
		pdfsubject={IEEE Transactions on Wireless Communications manuscript}
	}
	
	\title{Environment-Aware Near-Field Channel Estimation in XL-MIMO ISAC Systems: Exploiting Channel Knowledge Maps and Wireless Sensing}
	
	\author{Yuan~Guo,
		Siyao~Zhang,
		Yilong~Chen,
		Zixiang~Ren,
		Xianghao~Yu,~\IEEEmembership{Senior~Member,~IEEE,}
		Derrick~Wing~Kwan~Ng,~\IEEEmembership{Fellow,~IEEE,}
		and~Jie~Xu,~\IEEEmembership{Fellow,~IEEE}
		\thanks{Part of this work was presented at IEEE SPAWC 2026 in Athens, Greece~\cite{guo2026preliminary}.}
		\thanks{Y. Guo, Y. Chen, and J. Xu are with the School of Science and Engineering and the Future Network of Intelligence Institute, The Chinese University of Hong Kong (Shenzhen), Shenzhen, China (e-mail: guoyuan@cuhk.edu.cn; yilongchen@link.cuhk.edu.cn; xujie@cuhk.edu.cn).}
		\thanks{S. Zhang is with the School of Information Engineering, Guangdong University of Technology, Guangzhou 510006, China (e-mail: zhangsiyao@mails.gdut.edu.cn).}
		\thanks{Z. Ren is with the Department of Electrical and Computer Engineering, National University of Singapore, Singapore (e-mail: zixiang\_ren@nus.edu.sg).}
		\thanks{X. Yu is with the Department of Electrical Engineering, City University of Hong Kong, Hong Kong (e-mail: alex.yu@cityu.edu.hk).}
		\thanks{D. W. K. Ng is with the School of Electrical Engineering and Telecommunications, University of New South Wales, Sydney, NSW 2052, Australia (e-mail: w.k.ng@unsw.edu.au).}
		\thanks{\emph{(Corresponding author: Jie Xu.)}}}
	
	\maketitle
	
	\begin{abstract}
		This paper investigates downlink channel estimation in a near-field frequency-division duplex (FDD) integrated sensing and communication (ISAC) system, in which a base station (BS) equipped with an extremely large-scale antenna array serves a single-antenna user equipment (UE) while sensing dynamic targets in the surrounding environment. Accurate channel estimation in such systems is generally challenging, since the extremely large channel dimension incurs prohibitive pilot training and uplink feedback overhead. To address this challenge, we propose an environment-aware channel estimation framework that jointly exploits channel knowledge maps (CKMs) and wireless sensing to acquire \emph{a priori} knowledge of quasi-static propagation characteristics and real-time spatial information on dynamic sensing targets (STs), respectively. Specifically, we develop a novel CKM representation, termed the virtual object map (VOM), which stores the effective locations and long-term channel contribution powers of virtual objects characterizing dominant propagation paths associated with static environmental objects. The BS exploits the VOM to suppress static background echoes in the monostatic returns of its downlink pilots and extract spatial information about dynamic STs. Combining this information with the VOM-derived array responses yields a reduced-dimensional representation of the downlink channel. The BS estimates its instantaneous coefficients from the UE's quantized pilot feedback by weighted regularized least squares, with the stored contribution powers informing the regularization weights for the static components. Numerical results based on Sionna RT ray-tracing simulations demonstrate that the proposed framework achieves lower normalized mean-square error (NMSE) than both VOM-only and Sensing-only schemes across different extended-ST positions. Moreover, the proposed framework approaches the estimation accuracy of an ideal full-dimensional least-squares reference with substantially reduced pilot and feedback overhead. These results show that the same VOM can be reused as the target moves, while fusing it with real-time sensing information consistently improves downlink channel estimation accuracy.
	\end{abstract}
	
	
	\section{Introduction}\label{sec:introduction}
	
	Extremely large-scale multiple-input multiple-output (XL-MIMO) has emerged as a key enabling technology for realizing the upcoming sixth-generation wireless networks \cite{cui2023nfmimo,wang2024xltutorial}. Owing to the large physical apertures of the antenna arrays, XL-MIMO substantially extends the radiative near-field region, where spherical-wave propagation enables efficient beam focusing in both the angular and distance domains \cite{liu2023tutorial,lu2024xltutorial}. This distance-dependent transmission characteristic provides additional opportunities for spatial multiplexing and interference management and can also improve spatial resolution for sensing \cite{dai2,wang2023near}. To fully exploit these capabilities, accurate channel state information (CSI) is essential, whose acquisition is challenging due to the high channel dimensionality and the angle- and distance-dependent spatial responses \cite{cui9693928,zhang2024representation,liu10716601}. This challenge is particularly pronounced for practical frequency-division duplex (FDD) systems as conventional methods require long dedicated downlink pilot sequences and substantial uplink feedback to obtain such high-dimensional CSI~\cite{shen2016joint,sohrabi2021deep}.
	
	Existing studies have investigated near-field channel estimation by exploiting spherical-wave propagation models and sparse channel representations \cite{cui9693928,zhang2024representation,lu2023mixed}. Specifically, the authors in \cite{cui9693928} developed a polar-domain representation that jointly captures angle and distance information, together with on-grid and off-grid sparse recovery algorithms. Furthermore, to improve representation efficiency, \cite{zhang2024representation} introduced a distance-parameterized angular-domain dictionary and developed joint dictionary-learning and sparse-recovery methods. In addition, for environments with coexisting line-of-sight (LoS) and non-line-of-sight (NLoS) propagation paths, \cite{lu2023mixed} proposed a two-stage estimator that estimates the geometrically modeled LoS component and recovers the sparse NLoS components in the polar domain. Moreover, for channels comprising both near- and far-field paths, \cite{yue2024hybrid} developed a power-diffusion-aware orthogonal matching pursuit (OMP) algorithm leveraging a joint angular--polar representation, without requiring prior knowledge of the respective path counts. Despite exploiting channel sparsity, these methods still require significant downlink training and uplink feedback to identify dominant propagation paths and estimate their gains in FDD systems.
	
	Beyond these model-based approaches, environment-aware channel acquisition exploits site-specific propagation knowledge to reduce the overhead of online CSI acquisition~\cite{Zeng9373011,Zeng10430216}. In particular, channel knowledge maps (CKMs) and integrated sensing and communication (ISAC) offer two complementary approaches to environment-aware channel estimation. On the one hand, CKMs provide prior knowledge of location-dependent propagation characteristics, helping the base station (BS) estimate downlink channels with fewer pilot observations~\cite{Zeng9373011,Zeng10430216}. Specifically, the authors in \cite{Wu10287775} developed channel angle maps and beam index maps to facilitate hybrid beamforming with reduced real-time training overhead. Furthermore, for channel estimation, \cite{jiang2025ckm} proposed an interference-cancellation-based CKM construction method and exploited the resulting multipath information to derive channel covariance priors for Bayesian estimation. To account for temporal channel variations, \cite{wang2025ckm} combined CKM priors with historical CSI and multipath tracking for channel prediction, with performance evaluated leveraging measured channel datasets. In addition, focusing on XL-MIMO systems, \cite{awais2025ckm} developed a channel angle distance map to initialize near-field channel estimation, followed by parameter refinement adopting online observations. More recently, \cite{chen2026channelmap} investigated CKM-assisted near-field channel estimation with movable planar arrays, exploiting user and scatterer geometry for LoS and NLoS channel recovery. Meanwhile, dynamic CKMs have also been proposed to integrate quasi-static environmental knowledge with time-evolving channel representations and physical-layer processing \cite{jiang2026dynamic}. However, even when a user remains stationary, moving scatterers can potentially alter the dominant propagation paths before the CKM is updated~\cite{Zeng10430216,Wu10720902}, potentially degrading channel estimation accuracy.
	
	On the other hand, in ISAC systems, the BS can extract spatial information from sensing echoes from the environment and exploit it to facilitate channel estimation~\cite{huang2022joint,xu2024joint,ren2024sensing}. Specifically, the authors in \cite{huang2022joint} exploited joint burst sparsity to develop a two-stage framework for pilot optimization, target detection, and channel estimation. To capture spatial correlations between targets and scatterers, \cite{xu2024joint} introduced a location-domain channel representation and a non-stationary Markov random field model for joint scattering-environment sensing and channel estimation. For downlink channel acquisition with limited feedback, \cite{ren2024sensing} constructed a sparse channel representation from sensed scatterers and recovered the communication channel adopting feedback of the received downlink pilots. Furthermore, in distributed MIMO networks, \cite{zhou2025sensing} incorporated jointly sensed moving-target positions into a ray-tracing model to estimate communication channels under both LoS and NLoS conditions. To account for imperfect sensing information, \cite{wang2026bistatic} developed a sensing-assisted linear minimum mean-square error estimator for bistatic orthogonal frequency-division multiplexing systems, incorporating sensing parameter uncertainties into the channel correlation matrices. Moreover, \cite{Wu10720902} jointly exploited CKM information and real-time sensed dynamic-object locations for environment-aware channel estimation. Map-assisted sensing was also investigated in \cite{xu2024clam}, where a clutter angle map provides prior angular information for suppressing background echoes before target detection and parameter estimation. Such background suppression is important as strong reflections from static objects may obscure the echoes of dynamic targets, rendering their detection and parameter estimation challenging~\cite{luo2024clutter}.
	
	However, jointly exploiting CKM-based environmental knowledge and real-time sensing echoes for near-field channel acquisition requires addressing several interrelated issues. First, static environmental objects contribute to the communication channel but also inevitably generate strong background echoes that may interfere with target sensing \cite{Zeng10430216,luo2024clutter,xu2024clam}. Second, the channel representation needs to accommodate both the distributed scattering structure of extended targets and the localized spatial responses of point targets. Furthermore, although the sensing and communication links may share scattering objects, their complex path gains generally differ, while errors in explicitly estimated sensing parameters can propagate to channel reconstruction \cite{xu2024joint,ren2024sensing,wang2026bistatic}.

	To address these challenges, this paper proposes a joint CKM- and sensing-assisted near-field channel estimation framework for FDD XL-MIMO systems. The CKM provides prior knowledge of the propagation paths associated with static environmental objects (EOs), while real-time sensing echoes provide spatial information about dynamic sensing targets (STs). By fusing these two sources of information, the BS acquires the downlink channel of a user equipment (UE) with substantially reduced pilot and feedback overhead. The main contributions are summarized as follows:
	\begin{itemize}
		\item We develop a new CKM representation, termed the virtual object map (VOM), which represents effective first-hop points associated with static EOs. For a given transmitter--receiver pair, the VOM stores the three-dimensional coordinates of these points and the long-term average powers of their corresponding channel contributions, defined as the expected squared norm of the corresponding channel component. We design its offline construction and location-based query procedures for communication and monostatic sensing links. Specifically, the VOM provides communication-related responses to represent quasi-static propagation and sensing-related responses to suppress static background echoes.
		
		\item For the proposed framework, we present an ISAC-based downlink training protocol, in which the BS transmits pilot signals while collecting monostatic sensing echoes to acquire spatial information about dynamic STs. Meanwhile, the single-antenna UE quantizes its received pilot observations and feeds back the corresponding quantization indices to the BS. Since the echoes are obtained from the same pilots, sensing the dynamic STs incurs no additional training overhead.
		
		\item We exploit the VOM to suppress clutter interference in the sensing echo and estimate the spatial characteristics of dynamic STs from the processed echo. For extended STs, dominant spatial directions are extracted without explicitly localizing individual scattering points. For point STs, multiple signal classification (MUSIC) is employed to estimate target locations while accounting for the background suppression applied to the sensing echo.
		
		\item We combine the quasi-static path information provided by the VOM with the sensing-derived spatial characteristics of dynamic STs to form a reduced-dimensional representation of the downlink channel. We then estimate the instantaneous complex coefficients of this representation from quantized pilot feedback via weighted regularized least squares (LS), with the contribution powers stored in the VOM informing the regularization weights for the static components.

		\item We evaluate the proposed framework leveraging Sionna RT ray-tracing simulations in a three-dimensional street canyon. With the same static VOM reused as an extended ST moves, the proposed method achieves lower normalized mean-square error (NMSE) than the VOM-only, Sensing-only, and polar-domain OMP schemes, and approaches the ideal full-dimensional LS reference with substantially fewer pilots. Its gain over VOM-only becomes more pronounced with longer pilot sequences or a higher pilot signal-to-noise ratio (SNR). For point STs, the proposed method achieves the highest net downlink rate for both weak and strong targets, with the optimal pilot length being much smaller than the number of BS antennas.
	\end{itemize}
	
	Compared with our preliminary work~\cite{guo2026preliminary}, the present work exploits the contribution powers of individual virtual objects in channel estimation, supports VOM queries at unsampled UE locations, and develops a channel reconstruction method for resolvable point STs. It also extends the framework to three-dimensional environments and evaluates its performance with more realistic channels generated from ray-tracing data, considering different extended-ST positions, feedback resolutions, and VOM sampling spacings.
	
	\begin{figure}[!t]
		\centering
		\includegraphics[width=0.94\columnwidth,trim=0 28bp 0 26bp,clip]{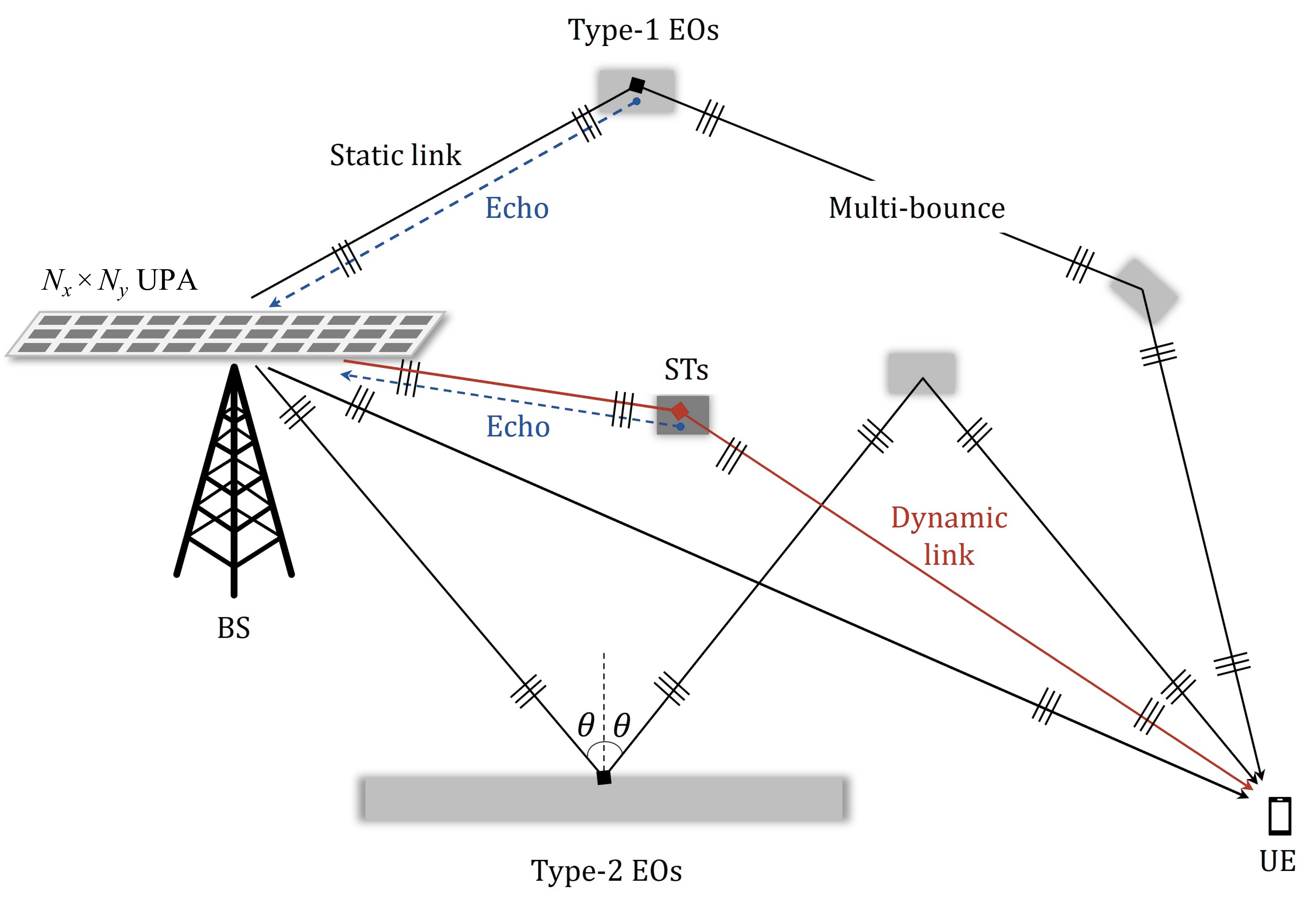}
		\caption{Illustration of the downlink communication paths and monostatic sensing echoes in the considered near-field FDD ISAC system. UPA denotes a uniform planar array.}
		\label{fig:system}
	\end{figure}

	The remainder of this paper is organized as follows. Section~\ref{sec:system} presents the system model. Section~\ref{sec:vom} introduces the VOM and describes its construction and query procedures. Section~\ref{sec:channel_estimation} develops the joint VOM- and sensing-assisted channel estimation framework. Section~\ref{sec:simulation} presents the simulation results. Finally, Section~\ref{sec:conclusion} concludes the paper.

	\emph{Notation:} Throughout this paper, vectors and matrices are denoted by bold lower- and upper-case letters, respectively. $\mathbb C^{m\times n}$ and $\mathbb R^{m\times n}$ denote the spaces of $m\times n$ matrices with complex and real entries, respectively. For a matrix $\mathbf A$, the symbols $\mathbf A^T$, $\mathbf A^H$, $\mathbf A^*$, and $\mathbf A^\dagger$ denote its transpose, complex conjugate transpose, elementwise complex conjugate, and Moore--Penrose pseudoinverse, respectively, while $\operatorname{rank}(\mathbf A)$ denotes its rank. For a nonsingular square matrix $\mathbf A$, $\mathbf A^{-1}$ denotes its inverse. $\mathbf I_n$ denotes the $n\times n$ identity matrix, and $\operatorname{diag}(x_1,\ldots,x_n)$ denotes a diagonal matrix with diagonal entries $x_1,\ldots,x_n$. The notation $|\cdot|$ denotes the magnitude of a scalar, while $\|\cdot\|_2$ and $\|\cdot\|_{\rm F}$ denote the Euclidean norm of a vector and the Frobenius norm of a matrix, respectively. $\mathcal{CN}(\mathbf m,\mathbf R)$ denotes the circularly symmetric complex Gaussian distribution with mean vector $\mathbf m$ and covariance matrix $\mathbf R$. The expectation operator is denoted by $\mathbb E\{\cdot\}$, $\lfloor x\rfloor$ denotes the largest integer not exceeding $x$, and ${\rm j}=\sqrt{-1}$ denotes the imaginary unit. $[x]_+$ denotes the positive part of $x$, defined as $\max\{x,0\}$.

	\begin{table*}[!t]
		\centering
		\caption{Summary of Notations}
		\label{tab:notation}
		\fontsize{7.5}{8.1}\selectfont
		\renewcommand{\arraystretch}{1.01}
		\setlength{\tabcolsep}{3.5pt}
		\setlength{\doublerulesep}{1.5pt}
		\begin{tabularx}{\textwidth}{|l|>{\hsize=0.70\hsize\linewidth=\hsize\raggedright\arraybackslash}X||l|>{\hsize=1.30\hsize\linewidth=\hsize\raggedright\arraybackslash}X|}
			\hline
			\textbf{Notation} & \textbf{Description} & \textbf{Notation} & \textbf{Description} \\
			\hline
			$\mathbf a(\mathbf p)$ & Near-field array response at $\mathbf p$ & $D$ & BS array aperture \\
			\hline
			$g=(o,m)$ & Virtual-object index: EO $o$, local region $m$ & $\mathbf h(\mathbf u),\mathbf H$ & Downlink channel vector and monostatic sensing channel matrix \\
			\hline
			$\mathcal I(\ell)$ & Ordered indices of selected virtual objects & $J,K$ & Numbers of virtual objects selected for communication and sensing, respectively \\
			\hline
			$N=N_xN_y$ & Number of antenna elements per UPA & $\mathcal M(\ell)$ & Coordinates and average contribution powers of the selected virtual objects \\
			\hline
			$\mathcal O_{\rm E},\mathcal O^{\mathrm{ST}}$ & Sets of quasi-static EOs and STs & $\mathcal P(o)$ & Resolvable BS-visible first-hop points of $o$ \\
			\hline
			$\overline p_g(\ell)$ & Average channel-contribution power of $g$ & $\mathbf q_n$ & Position of the $n$th BS antenna pair \\
			\hline
			$\mathbf q_0$ & Array reference point & $\mathbf s_g(\ell)$ & Effective first-hop coordinate of virtual object $g$ \\
			\hline
			$\mathbf u$ & UE location & $\ell$ & VOM query key (UE position or BS receiver) \\
			\hline
			$\beta(\mathbf u,\mathbf s)$ & Equivalent downlink coefficient at $\mathbf s$ & $\gamma(\mathbf s)$ & Monostatic sensing coefficient at $\mathbf s$ \\
			\hline
			$\kappa$ & Wavenumber, $\kappa=2\pi/\lambda$ & $\lambda$ & Downlink carrier wavelength \\
			\hline
		\end{tabularx}
	\end{table*}
	\section{System Model}
	\label{sec:system}
	We consider a near-field FDD ISAC system, in which an XL-MIMO BS serves a single-antenna UE while performing monostatic sensing of the surrounding environment by reusing the transmitted downlink waveform \cite{wang2023near,huang2022joint}. The UE is located at $\mathbf u=[x_{\rm u},y_{\rm u},z_{\rm u}]^T\in\mathcal A$, where $x_{\rm u},y_{\rm u},z_{\rm u}$ denote its Cartesian coordinates, and $\mathcal A\subset\mathbb R^3$ denotes the three-dimensional region of interest containing the UE, the static EOs, and the dynamic STs. The UE location $\mathbf u$ is assumed to be perfectly known at the BS, which can be acquired through standardized cellular positioning procedures \cite{3gpp38305}.
	
	Furthermore, we consider a propagation environment within the region $\mathcal A$, where physical objects interact with the transmitted signals and generate multipath components (MPCs). Following the physical-object classification adopted for ISAC in 3GPP TR~38.901~\cite{3gpp38901v19}, we distinguish STs from two types of EOs, assuming that STs are dynamic and EOs are static, as illustrated in Fig.~\ref{fig:system} and described below.
	\begin{itemize}
		\item \textbf{Dynamic STs:} Objects of interest whose locations or electromagnetic properties may vary across coherence blocks. We focus on scattering-type STs, which reradiate the incident signal over a broad angular range from one or more resolvable interaction points. Specifically, we consider two types of STs, namely point STs and extended STs. A point ST is modeled by a single interaction point, whereas an extended ST may have multiple resolvable interaction points \cite{liu2022crb}. Here, an interaction point refers to a location where the target scatters the incident signal.
		\item \textbf{Type-1 EOs:} Static compact objects with known locations, such as lamp posts, traffic signs, and small structural objects, which scatter or diffract the incident signal from fixed interaction points and whose contributions persist over a long time.
		\item \textbf{Type-2 EOs:} Static electrically large objects with known surfaces, such as walls, building facades, and the ground, which primarily produce specular reflections with interaction points determined by the transmitter--surface--receiver geometry \cite{yun2015raytracing}.
	\end{itemize}

	Since the uplink and downlink operate in distinct frequency bands, the BS does not directly infer the instantaneous downlink channel from the uplink channel, but instead acquires it through dedicated downlink training and the UE's limited feedback \cite{Love2008,shen2016joint}. The BS is equipped with co-located $N_x\times N_y$ transmit (Tx) and receive (Rx) uniform planar arrays (UPAs) of identical geometry, each comprising $N=N_xN_y$ antenna elements. Let $\mathbf q_n=[x_n,y_n,z_n]^T\in\mathbb R^3$ denote the fixed position of the $n$th Tx/Rx antenna pair, $n=1,\ldots,N$. Furthermore, the array reference point is defined as $\mathbf q_0=\frac{1}{N}\sum_{n=1}^{N}\mathbf q_n$. Table~\ref{tab:notation} summarizes the main symbols adopted in this paper.
	
	Let $d_x$ and $d_y$ denote the spacings between adjacent antenna elements along the two dimensions of each UPA. The array aperture, defined as the maximum distance between any two antenna phase centers, is
	\begin{equation}
		D=\sqrt{(N_x-1)^2d_x^2+(N_y-1)^2d_y^2}.
		\label{eq:aperture}
	\end{equation}
	For the propagation points of interest $\mathbf p\in\mathcal A$, we assume that their distances to the array reference point lie within the radiative near-field region \cite{cui2023nfmimo,liu2023tutorial}, i.e.,
	\begin{equation}
		0.62\sqrt{\frac{D^3}{\lambda}}<\left\|\mathbf p-\mathbf q_0\right\|_2<\frac{2D^2}{\lambda},
		\label{eq:radiative_near_field_region}
	\end{equation}
	where $\lambda$ denotes the downlink carrier wavelength. Accordingly, we account for the element-dependent propagation loss and spherical phase variations in the array response. Specifically, for an arbitrary spatial point $\mathbf p\in\mathcal A$, the near-field array response of the fixed BS array under LoS propagation is given by \cite{liu2023tutorial,wang2023near}
	\begin{equation}
		\mathbf a(\mathbf p)=\frac{1}{2\kappa}\left[\frac{\mathrm e^{-{\rm j}\kappa\|\mathbf p-\mathbf q_1\|_2}}{\|\mathbf p-\mathbf q_1\|_2},\ldots,\frac{\mathrm e^{-{\rm j}\kappa\|\mathbf p-\mathbf q_N\|_2}}{\|\mathbf p-\mathbf q_N\|_2}\right]^T,
		\label{eq:near_field_array_response}
	\end{equation}
	where $\kappa=2\pi/\lambda$ denotes the wavenumber and $\mathbf a(\mathbf p)\in\mathbb C^N$. 
	
	Apart from the direct LoS component, one or more physical objects may introduce additional propagation paths between the BS and the UE. In practice, the downlink communication and monostatic sensing links may interact with the same EOs and STs, but the corresponding complex path gains generally differ. To incorporate these objects into the channel model, we adopt a BS-side first-hop representation for each resolvable object-induced MPC, following the scatterer-based near-field channel models in \cite{liu2023tutorial,lu2023mixed}.
	
	For a given MPC, let $\mathbf s\in\mathbb R^3$ denote the first interaction point encountered along the propagation path from the BS. Under the adopted narrowband channel model, we assume that the relevant BS antenna elements share an identical interaction point and that the interaction at $\mathbf s$ and the subsequent propagation can be represented by an antenna-independent complex coefficient $\beta(\mathbf u,\mathbf s)\in\mathbb C$. This coefficient incorporates the remaining propagation distances and material-dependent interaction effects. The antenna-dependent propagation from the BS array to $\mathbf s$ is characterized by the near-field response $\mathbf a(\mathbf s)$. Accordingly, the contribution of this MPC to the downlink channel is modeled as $\beta(\mathbf u,\mathbf s)\mathbf a(\mathbf s)$, without explicitly parameterizing the subsequent interaction sequence.
	
	Hence, based on the above first-hop representation, the downlink channel between the BS and the UE located at $\mathbf u$ is modeled as
	\begin{equation}
		\begin{aligned}
			&\mathbf h(\mathbf u)=\chi_{\rm LoS}(\mathbf u)\,\mathbf a(\mathbf u)+\sum_{o\in\mathcal O^{\mathrm{T1}}}\sum_{\mathbf s\in\mathcal P(o)}\beta(\mathbf u,\mathbf s)\mathbf a(\mathbf s)\\
			&{}+\sum_{o\in\mathcal O^{\mathrm{T2}}}\sum_{\mathbf s\in\mathcal P(o)}\beta(\mathbf u,\mathbf s)\mathbf a(\mathbf s)+\sum_{o\in\mathcal O^{\mathrm{ST}}}\sum_{\mathbf s\in\mathcal P(o)}\beta(\mathbf u,\mathbf s)\mathbf a(\mathbf s),
		\end{aligned}
		\label{eq:downlink_channel}
	\end{equation}
	where $\chi_{\rm LoS}(\mathbf u)\in\{0,1\}$ is the LoS visibility indicator, equal to one when the direct LoS path is available and zero otherwise; $\mathcal O^{\mathrm{T1}}$, $\mathcal O^{\mathrm{T2}}$, and $\mathcal O^{\mathrm{ST}}$ denote the sets of Type-1 EOs, Type-2 EOs, and STs, respectively; and $\mathcal P(o)$ denotes the finite set collecting resolvable BS-visible first-hop points of object $o$, with $\beta(\mathbf u,\mathbf s)=0$ if $\mathbf s\in\mathcal P(o)$ does not contribute to the channel of the UE located at $\mathbf u$. Note that the Type-1 and Type-2 EO terms constitute the quasi-static environmental component of the channel, whereas the ST term describes its time-varying component across coherence blocks \cite{Wu10720902,ren2024sensing}.
	
	Similarly, the round-trip channel for monostatic sensing is modeled as\footnote{Only single-interaction echoes are considered, while indirect NLoS echoes are neglected owing to the additional propagation and reflection losses they incur \cite{liu2022crb,huang2022joint,wang2023near,ren2024sensing,tagliaferri2024dual}.}
	\begin{equation}
		\begin{aligned}
			\mathbf H
			&=\sum_{o\in\mathcal O^{\mathrm{T1}}}\sum_{\mathbf s\in\mathcal P(o)}\gamma(\mathbf s)\mathbf a(\mathbf s)\mathbf a^{T}(\mathbf s)\\
			&{}+\sum_{o\in\mathcal O^{\mathrm{T2}}}\sum_{\mathbf s\in\mathcal P(o)}\gamma(\mathbf s)\mathbf a(\mathbf s)\mathbf a^{T}(\mathbf s)\\
			&{}+\sum_{o\in\mathcal O^{\mathrm{ST}}}\sum_{\mathbf s\in\mathcal P(o)}\gamma(\mathbf s)\mathbf a(\mathbf s)\mathbf a^{T}(\mathbf s),
		\end{aligned}
		\label{eq:sensing_channel}
	\end{equation}
	where $\mathbf H\in\mathbb C^{N\times N}$ and $\gamma(\mathbf s)\in\mathbb C$ denotes the monostatic sensing coefficient associated with $\mathbf s$, with $\gamma(\mathbf s)=0$ if $\mathbf s$ does not produce a resolvable monostatic return.  The UE itself is assumed to produce no resolvable echo, and thus its echo contribution is excluded from \eqref{eq:sensing_channel}.

	For a Type-1 EO, we assume that the same first-hop points contribute to both the communication and monostatic sensing links, whereas for a Type-2 EO the specular point of the monostatic sensing link generally differs from the UE-dependent specular point of the communication link. Both points are included in $\mathcal P(o)$, with their coefficients set to zero for the links to which they do not contribute. For each ST $o\in\mathcal O^{\mathrm{ST}}$, define its communication-active and monostatic-active supports as $\mathcal S_{\rm c}(o,\mathbf u)=\{\mathbf s\in\mathcal P(o):\beta(\mathbf u,\mathbf s)\neq0\}$ and $\mathcal S_{\rm s}(o)=\{\mathbf s\in\mathcal P(o):\gamma(\mathbf s)\neq0\}$, respectively. Motivated by the broad angular scattering of the STs considered here, we assume
	\begin{equation}
		\mathcal S_{\rm c}(o,\mathbf u)\subseteq\mathcal S_{\rm s}(o),\qquad\forall\,o\in\mathcal O^{\mathrm{ST}}.
		\label{eq:shared_support}
	\end{equation}
	That is, every ST interaction point contributing to the downlink channel of a particular UE also produces a nonzero monostatic return, while the monostatic link may observe additional ST points that do not contribute to the channel of that UE. The BS can therefore use echoes of the downlink pilots to obtain spatial information about dynamic STs. For static EOs, a VOM constructed offline stores the coordinates of effective first-hop points and the long-term average powers of the corresponding channel contributions. For a given link, these entries can be reused across coherence blocks as long as the EO geometry remains quasi-static.

	\section{VOM Construction and Query}
	\label{sec:vom}
	
	In this section, we introduce the VOM and describe its construction and query procedures for the communication and monostatic sensing links. Specifically, we first define the information stored in the VOM, then describe its offline construction exploiting propagation data from the static environment, and finally present the corresponding query procedure.
	
	\subsection{VOM Representation}
	\label{subsec:vom_representation}
	
	We develop a particular type of CKM~\cite{Zeng9373011,Zeng10430216}, termed the VOM. Each virtual object represents a local interaction region of a static EO through an effective BS-visible first-hop point. To reduce storage requirements, the communication VOM is tabulated at a finite set of UE locations. At each sampled location $\mathbf u_i$, it stores the three-dimensional coordinates of the associated virtual objects, the long-term average powers of their downlink channel contributions, and the LoS visibility indicator for that location. For the fixed monostatic sensing link, a single set of virtual-object coordinates and average contribution powers is stored and reused for all UE locations. Specifically, the locations determine the near-field spatial responses associated with the EOs, while the powers quantify the average strengths of their channel contributions. The resulting VOM provides a geometric and power-based representation of quasi-static propagation for both the communication and monostatic sensing links. To this end, let $\mathcal O_{\rm E}=\mathcal O^{\mathrm{T1}}\cup\mathcal O^{\mathrm{T2}}$ denote the set of EOs represented in the VOM. Note that a physical EO may give rise to multiple virtual objects corresponding to different interaction regions. Accordingly, we index these virtual objects by
	\begin{equation}
		\mathcal G
		=
		\bigl\{
		g=(o,m):
		o\in\mathcal O_{\rm E},\;
		m=1,\ldots,M_o
		\bigr\},
		\label{eq:vom_entry_library}
	\end{equation}
	where $o$ identifies the physical EO, $M_o$ denotes the number of its local interaction regions, and $m$ indexes these regions.
	
	With the transmitting BS array fixed, let $\ell$ denote the receiving end of the link specified by the VOM query. For the communication link, $\ell=\mathbf u$ is the UE position. As for the monostatic sensing link, $\ell=\mathrm{BS}$ identifies the co-located BS receiver. For the link specified by $\ell$, the VOM characterizes each associated virtual object $g$ by its coordinate $\mathbf s_g(\ell)\in\mathbb R^3$ and long-term average channel contribution power $\overline p_g(\ell)$. These quantities are link-dependent, since different transmitter--receiver configurations may give rise to different propagation paths through the same EO.
	
	For the communication and monostatic sensing links, the VOM selects the $J$ and $K$ virtual objects with the largest long-term average channel contribution powers, respectively. Indeed, this selection retains the dominant contributions from static EOs for each link. For a given transmitter--receiver pair, the long-term average channel contribution power of virtual object $g$ is defined as
	\begin{equation}
		\overline p_g(\ell)=
		\begin{cases}
			\mathbb E\!\bigl\{|\beta(\mathbf u,\mathbf s_g(\ell))|^2\bigr\}\,\|\mathbf a(\mathbf s_g(\ell))\|_2^2, & \ell=\mathbf u,\\[1mm]
			\mathbb E\!\bigl\{|\gamma(\mathbf s_g(\ell))|^2\bigr\}\,\|\mathbf a(\mathbf s_g(\ell))\|_2^4, & \ell=\mathrm{BS},
		\end{cases}
		\label{eq:vom_entry_power}
	\end{equation}
	where the first case gives the expected squared Euclidean norm of the downlink channel contribution and the second case gives the expected squared Frobenius norm of the monostatic sensing channel contribution. Based on these powers, we rank the virtual objects with positive contributions in descending order such that $\overline p_{g_1}(\ell)\geq\overline p_{g_2}(\ell)\geq\cdots$. The ordered indices of the selected virtual objects are collected as
	\begin{equation}
		\mathcal I(\ell)
		=
		\begin{cases}
			(g_1,\ldots,g_J),
			&
			\ell
			=
			\mathbf u,
			\\[1mm]
			(g_1,\ldots,g_K),
			&
			\ell
			=
			\mathrm{BS}.
		\end{cases}
		\label{eq:vom_dominant_indices}
	\end{equation}
	Accordingly, the VOM returns the coordinates and contribution powers of the selected virtual objects through the mapping
	\begin{equation}
		\mathcal M:\;\ell
		\longmapsto
		\begin{bmatrix}
			\mathbf s_{g_1}(\ell)
			& \cdots
			& \mathbf s_{g_L}(\ell)
			\\
			\overline p_{g_1}(\ell)
			& \cdots
			& \overline p_{g_L}(\ell)
		\end{bmatrix},
		\label{eq:vom_mapping}
	\end{equation}
	where $L=J$ for the communication link and $L=K$ for the monostatic sensing link. The output is a $4\times L$ matrix, with each column containing the three-dimensional coordinate and long-term average contribution power of one selected virtual object. For the communication link, the LoS visibility indicator $\chi_{\rm LoS}(\mathbf u)$ is additionally provided alongside this output.

	\subsection{VOM Construction}
	\label{subsec:vom_construction}
	
	We construct the communication and sensing VOMs offline adopting ray-traced propagation paths in the static environment. Specifically, we group paths associated with the same EO according to the proximity of their first-hop interaction points and determine the effective coordinates and contribution powers of the resulting virtual objects. Owing to recent advances in three-dimensional scene reconstruction and the increasing availability of open geospatial data, site-specific three-dimensional models of real-world environments can be constructed \cite{wysocki2024citymodels,zhu2025globalbuildingatlas}. For example, geographical data from OpenStreetMap can be incorporated into three-dimensional (3D) modeling tools such as Blender to generate scene models for ray tracing \cite{wu2025ckmimagenet}. Combined with appropriate material properties, these models enable the offline construction of the VOM via ray tracing \cite{Zeng9373011,Zeng10430216,Wu10287775}. In particular, ray-tracing tools such as Sionna RT \cite{sionna} can provide the required propagation geometry and complex path coefficients. With the BS array fixed, communication paths are obtained between the reference point $\mathbf q_0=\frac{1}{N}\sum_{n=1}^{N}\mathbf q_n$ and the sampled UE locations $\mathbf u_i$, together with the LoS visibility indicators at these locations. For each object-induced path, the available information includes its interaction points, associated EOs, and complex channel coefficient. For monostatic sensing, single-interaction paths from the BS reference point to the static EOs and back are obtained. Since these paths depend only on the fixed BS and static environment, the sensing VOM is constructed once and reused across UE locations.
	
	Specifically, at each sampled UE location $\mathbf u_i$, we collect the object-induced propagation paths of the corresponding BS--UE link and group them according to the first EO encountered along each propagation direction from the BS. Within each group, paths with nearby first-hop points are further clustered to identify the local interaction regions of that EO. Each resulting cluster defines a virtual object, whose coordinate is computed as a weighted average of the first-hop points in the cluster, with weights proportional to the squared magnitudes of the corresponding path coefficients evaluated at the BS reference point. The same grouping and clustering procedure is applied to the monostatic sensing paths to construct the sensing virtual objects. For the communication VOM, clusters associated with the same EO and corresponding local interaction region across sampled UE locations are assigned consistent virtual-object indices.
	
	For each virtual object $g$, let $\mathbf h_g(\mathbf u_i)$ and $\mathbf H_g$ denote the aggregate communication and sensing channel contributions of the paths in its cluster, respectively. These quantities are obtained by coherently summing the corresponding complex path contributions across the array elements. The element-dependent contribution of each path is determined by its complex coefficient at the BS reference point and the spherical-wave response ratio between the antenna element and $\mathbf q_0$, with both transmit and receive responses accounted for in the sensing link. Since the paths within a cluster have nearby first-hop points, their aggregate contribution is described by the response at the virtual-object coordinate $\mathbf s_g$ and an equivalent complex coefficient. Specifically, the coefficients that minimize the squared representation errors for $\mathbf h_g(\mathbf u_i)$ and $\mathbf H_g$ are
	\begin{equation}
		\widehat{\beta}(\mathbf u_i,\mathbf s_g)
		=
		\frac{
			\mathbf a^{H}(\mathbf s_g)
			\mathbf h_g(\mathbf u_i)
		}{
			\|\mathbf a(\mathbf s_g)\|_2^2
		},
		\label{eq:vom_rt_communication_coefficient}
	\end{equation}
	and
	\begin{equation}
		\widehat{\gamma}(\mathbf s_g)
		=
		\frac{
			\mathbf a^{H}(\mathbf s_g)
			\mathbf H_g
			\mathbf a^{*}(\mathbf s_g)
		}{
			\|\mathbf a(\mathbf s_g)\|_2^4
		},
		\label{eq:vom_rt_sensing_coefficient}
	\end{equation}
	respectively, where $\mathbf s_g$ denotes the virtual-object coordinate for the link under consideration. The corresponding contribution powers follow from \eqref{eq:vom_entry_power}, with the expected squared coefficient magnitudes estimated by averaging over repeated observations of the same link when available. The resulting coordinates and contribution powers are stored for subsequent VOM queries.
	
	\subsection{VOM Query}
	\label{subsec:vom_query}
	
	First, the BS queries the communication VOM at the given UE location $\mathbf u$. If $\mathbf u$ coincides with a sampled UE location, the BS retrieves the coordinates and average contribution power of each stored virtual object, together with the LoS visibility indicator for that UE location. Otherwise, the BS interpolates the effective first-hop coordinates and average contribution powers of the virtual objects for the given UE location adopting inverse distance weighting \cite{shepard1968interpolation,Zeng10430216,Wu10287775} over the $L_{\rm q}$ nearest sampled UE locations, whose indices are collected in $\mathcal N_{\rm q}(\mathbf u)$. For example, the specular reflection point on a fixed wall may vary with the UE location. For each virtual object, we employ only neighboring locations where it is stored and give larger weights to closer locations. Let $\mathcal G_i$ denote the set of indices of the virtual objects stored at location $\mathbf u_i$. The candidate virtual objects are those stored at one or more of the neighboring locations. Based on the consistent virtual-object indices across sampled locations, the samples available for interpolating virtual object $g$ are identified as $\mathcal N_g(\mathbf u)=\{i\in\mathcal N_{\rm q}(\mathbf u):g\in\mathcal G_i\}$.
	
	Second, for each candidate virtual object with $\mathcal N_g(\mathbf u)\neq\varnothing$, the interpolation weights are given by $w_{i,g}(\mathbf u)=\|\mathbf u-\mathbf u_i\|_2^{-\nu}/\sum_{j\in\mathcal N_g(\mathbf u)}\|\mathbf u-\mathbf u_j\|_2^{-\nu}$, where $i\in\mathcal N_g(\mathbf u)$ and $\nu>0$ controls how rapidly the weights decrease with distance.
	
	Accordingly, the coordinate of virtual object $g$ at the queried UE location is estimated as
	\begin{equation}
		\widehat{\mathbf s}_g(\mathbf u)
		=
		\sum\nolimits_{i\in\mathcal N_g(\mathbf u)}
		w_{i,g}(\mathbf u)
		\mathbf s_g(\mathbf u_i).
		\label{eq:vom_query_point}
	\end{equation}
	The corresponding contribution power is interpolated in the logarithmic domain to accommodate the dynamic range of the stored positive powers, yielding
	\begin{equation}
		\widehat p_g(\mathbf u)
		=
		\exp\Bigl(
		\sum\nolimits_{i\in\mathcal N_g(\mathbf u)}
		w_{i,g}(\mathbf u)
		\log\overline p_g(\mathbf u_i)
		\Bigr).
		\label{eq:vom_query_power}
	\end{equation}
	For a query at a sampled location, $\widehat{\mathbf s}_g$ and $\widehat p_g$ denote the directly retrieved coordinates and powers.
	
	\begin{figure}[!t]
		\centering
		\includegraphics[width=\columnwidth,trim=0 5bp 0 3bp,clip]{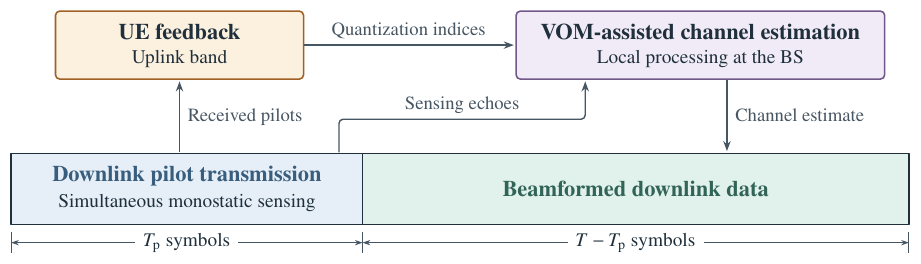}
		\caption{Operation protocol for joint VOM- and sensing-assisted downlink channel estimation and subsequent data transmission.}
		\label{fig:fdd_protocol}
	\end{figure}
	
	Third, the $J$ dominant virtual objects are selected according to their queried contribution powers, with their coordinates denoted by $\widehat{\mathbf s}_{{\rm c},j}(\mathbf u)$, $j=1,\ldots,J$. For an unsampled UE location, the LoS visibility indicator $\chi_{\rm LoS}(\mathbf u)$ is determined from the known scene geometry and returned alongside the selected coordinates and powers. For monostatic sensing, the transmitter--receiver pair is fixed, so the $K$ dominant virtual objects are retrieved directly without spatial interpolation. The communication VOM thus provides the virtual-object coordinates, long-term contribution powers, and LoS visibility information for the downlink. To estimate the instantaneous downlink channel, the BS must additionally extract spatial information about dynamic STs from sensing echoes and recover the channel coefficients from quantized pilot feedback.

	\section{Joint VOM- and Sensing-Assisted Near-Field Channel Estimation}
	\label{sec:channel_estimation}
	
	In this section, we present the proposed joint VOM- and sensing-assisted near-field channel estimation method. We first describe the operation protocol and then develop the channel estimation algorithm for extended STs, which fuses the VOM information with the ST-related spatial structure extracted from the sensing echo. Finally, we consider point STs as a special case, where the estimated target locations are used to construct the corresponding near-field array responses for channel reconstruction.
	
	\subsection{Operation Protocol}
	\label{subsec:operation_protocol}
	
	We adopt a block-based operation protocol for FDD systems, in which the BS acquires the instantaneous downlink channel through downlink training and limited UE feedback \cite{Love2008,shen2016joint}. Each coherence block consists of $T$ symbol intervals. As shown in Fig.~\ref{fig:fdd_protocol}, the first $T_{\rm p}$ intervals are exploited concurrently for downlink training and monostatic sensing, while the remaining $T-T_{\rm p}$ intervals are allocated to downlink data transmission \cite{ren2024sensing}. Feedback and processing delays are assumed negligible such that the estimated channel is available before data transmission \cite{jindal2006finite,yang2020ofdm}.
	
	During channel acquisition, the BS transmits the known pilot matrix
	\begin{equation}
		\mathbf Z
		=
		\left[\mathbf z_1,\ldots,\mathbf z_{T_{\rm p}}\right]
		\in\mathbb C^{N\times T_{\rm p}},
		\label{eq:pilot_matrix}
	\end{equation}
	where $\mathbf z_t\in\mathbb C^N$ is the pilot vector transmitted during the $t$th interval. The average pilot transmit power per interval is $P_{\rm p}=\frac{1}{T_{\rm p}}\mathbb E\{\|\mathbf Z\|_{\rm F}^{2}\}$. The same pilots are reused for both downlink training and the monostatic sensing described below.
	The received pilot observations at the UE are thus given by
	\begin{equation}
		\mathbf y
		=
		\mathbf Z^{T}\mathbf h(\mathbf u)
		+
		\mathbf n_{\rm c},
		\label{eq:pilot_observation}
	\end{equation}
	where $\mathbf y\in\mathbb C^{T_{\rm p}}$, and $\mathbf n_{\rm c}\sim\mathcal{CN}(\mathbf 0,\sigma_{\rm c}^{2}\mathbf I_{T_{\rm p}})$ denotes the receiver noise. The UE then separately quantizes the real and imaginary parts of each entry of $\mathbf y$ using $b_{\rm q}$ bits per real-valued component with quantization step $\Delta$.\footnote{We adopt uniform scalar quantization with midpoint reconstruction levels and saturation at the outermost levels \cite{gray1998quantization,shirani2009feedback}. The quantization range and reconstruction levels are predetermined and known to both the UE and the BS.} 
	The corresponding quantization indices are fed back to the BS over an error-free feedback link \cite{ren2024sensing}. Using these indices, the BS reconstructs the quantized observations as
	\begin{equation}
		\widehat{\mathbf y}
		=
		\mathbf y+\mathbf e_{\rm q},
		\label{eq:quantized_feedback}
	\end{equation}
	where $\mathbf e_{\rm q}\in\mathbb C^{T_{\rm p}}$ denotes the quantization error introduced by scalar quantization at the UE.
	Meanwhile, the BS adopts the same transmitted pilots for monostatic sensing \cite{huang2022joint}, yielding the echo observation matrix
	\begin{equation}
		\mathbf E
		=
		\mathbf H\mathbf Z+\mathbf N_{\rm s},
		\label{eq:echo_observation}
	\end{equation}
	where $\mathbf E\in\mathbb C^{N\times T_{\rm p}}$ contains the echo observations collected over the $T_{\rm p}$ pilot intervals, and $\mathbf N_{\rm s}\in\mathbb C^{N\times T_{\rm p}}$ denotes the sensing receiver noise with independent entries distributed as $\mathcal{CN}(0,\sigma_{\rm s}^{2})$.
	
	With the pilot feedback and sensing echoes available, the BS queries the VOM at $\ell=\mathbf u$ to obtain the virtual-object coordinates, their contribution powers, and the LoS visibility indicator for the BS--UE link, and at $\ell=\mathrm{BS}$ to acquire the background virtual-object coordinates for the monostatic sensing link. Using the queried information, the sensing echo matrix $\mathbf E$, and the quantized pilot feedback $\widehat{\mathbf y}$, the BS reconstructs the instantaneous downlink channel for subsequent data transmission. The reconstruction procedure is detailed in the following subsection.
	
	\subsection{VOM- and Sensing-Assisted Channel Estimation}
	\label{subsec:joint_channel_estimation}
	
	As shown in \eqref{eq:downlink_channel}, the static EOs and the dynamic STs both contribute to the downlink channel. The VOM provides the effective first-hop coordinates and long-term average contribution powers associated with static EOs. The BS must infer the spatial structure of the dynamic ST contribution from the current echo and estimate the instantaneous downlink weights of both components from the UE's quantized pilot feedback.
	
	First, the BS uses the virtual-object coordinates returned by the VOM for the BS--UE link to construct the communication response matrix
	\begin{equation}
		\mathbf A_{\rm c}(\mathbf u)
		=
		\bigl[
		\mathbf a(\widehat{\mathbf s}_{{\rm c},1}(\mathbf u)),
		\ldots,
		\mathbf a(\widehat{\mathbf s}_{{\rm c},J}(\mathbf u))
		\bigr]
		\in\mathbb C^{N\times J}.
		\label{eq:communication_response_matrix}
	\end{equation}
	When $\chi_{\rm LoS}(\mathbf u)=1$, the direct LoS response is included separately as $\mathbf a_{\rm LoS}(\mathbf u)=\mathbf a(\mathbf u)$; otherwise, no LoS column is included. For the monostatic sensing link, the BS constructs the sensing-background response matrix $\mathbf A_{\rm bg}\in\mathbb C^{N\times K}$ by evaluating the array responses at each of the $K$ virtual-object coordinates returned by the sensing VOM and placing these responses in its columns.
	
	For extended STs, the sensing echoes may contain contributions from multiple interaction points whose numbers and locations are unknown. In the second step, the BS suppresses the quasi-static background described by the sensing VOM and extracts the dominant spatial directions associated with the STs. To this end, the BS performs the economy-size singular value decomposition (SVD) $\mathbf A_{\rm bg}=\mathbf U_{\rm bg}\boldsymbol\Sigma_{\rm bg}\mathbf V_{\rm bg}^{H}$, where the left singular vectors associated with the nonzero singular values form an orthonormal basis for the column space of $\mathbf A_{\rm bg}$. Let $K'$ denote the numerical rank of $\mathbf A_{\rm bg}$, i.e., the number of singular values exceeding a prescribed small tolerance relative to the largest one, which discards directions produced by nearly collinear background responses. The left singular vectors associated with these $K'$ singular values form the background basis given by
	\begin{equation}
		\mathbf Q_{\rm bg}
		=
		\mathbf U_{\rm bg}(:,1:K')
		\in\mathbb C^{N\times K'},
		\label{eq:background_basis}
	\end{equation}
	which satisfies $\mathbf Q_{\rm bg}^{H}\mathbf Q_{\rm bg}=\mathbf I_{K'}$ and spans the same space as $\mathbf A_{\rm bg}$ up to the discarded directions. The BS then removes the corresponding receive-array components aligned with the background through the orthogonal projection \cite{scharf1994matched,luo2024clutter}
	\begin{equation}
		\widetilde{\mathbf E}
		=
		\left(
		\mathbf I_N-\mathbf Q_{\rm bg}\mathbf Q_{\rm bg}^{H}
		\right)\mathbf E.
		\label{eq:vom_conditioned_echo}
	\end{equation}
	Substituting \eqref{eq:sensing_channel} into \eqref{eq:echo_observation}, the processed echo becomes
	\begin{equation}
		\begin{aligned}
			\widetilde{\mathbf E}
			&=\sum_{o\in\mathcal O^{\mathrm{ST}}}\sum_{\mathbf s\in\mathcal P(o)}\gamma(\mathbf s)\\
			&\qquad{}\times\left(\mathbf I_N-\mathbf Q_{\rm bg}\mathbf Q_{\rm bg}^{H}\right)
			\mathbf a(\mathbf s)\mathbf a^{T}(\mathbf s)\mathbf Z+\widetilde{\mathbf W},
		\end{aligned}
		\label{eq:processed_echo_structure}
	\end{equation}
	where $\widetilde{\mathbf W}$ collects the residual quasi-static background contributions and the projected sensing noise. The ST-induced component of $\widetilde{\mathbf E}$ is thus supported on the projected ST responses, whose dominant directions can be extracted from the left singular vectors of $\widetilde{\mathbf E}$.	Accordingly, the BS computes the economy-size SVD $\widetilde{\mathbf E}=\mathbf U\boldsymbol\Sigma\mathbf V^{H}$, where $\boldsymbol\Sigma=\operatorname{diag}(\sigma_1,\ldots,\sigma_{T_{\rm p}})$ with $\sigma_1\geq\cdots\geq\sigma_{T_{\rm p}}\geq0$, and retains the $r$ leading left singular vectors, with
	\begin{equation}
		r
		=
		\min\left\{
		r_{\max},
		\min\left\{
		k:
		\frac{\sum_{i=1}^{k}\sigma_i^2}
		{\sum_{i=1}^{T_{\rm p}}\sigma_i^2}
		\geq\eta
		\right\}
		\right\},
		\label{eq:st_subspace_dimension}
	\end{equation}
	where $\eta\in(0,1)$ is the target energy-coverage ratio and
	\begin{equation}
		r_{\max}=\max\left\{0,\left\lfloor\frac{T_{\rm p}-J-1}{2}\right\rfloor\right\}.
		\label{eq:r_max}
	\end{equation}
	is the maximum retained dimension. Here, $J+1$ accounts for the maximum number of VOM-derived columns $\mathbf a_{\rm LoS}(\mathbf u)$ and $\mathbf A_{\rm c}(\mathbf u)$ in the joint representation below, and the factor $1/2$ keeps the total number of coefficients well below the number of feedback observations. The sensing-derived basis is then given by
	\begin{equation}
		\widehat{\mathbf U}
		=
		\mathbf U(:,1:r)
		\in\mathbb C^{N\times r},
		\label{eq:retained_st_subspace}
	\end{equation}
	where $\widehat{\mathbf U}^{H}\widehat{\mathbf U}=\mathbf I_r$.
	
	Under the assumption in \eqref{eq:shared_support}, the ST interaction points contributing to the downlink channel also generate monostatic returns, allowing the BS to extract spatial information about the ST-induced channel component from the sensing echoes. With sufficient pilot excitation and sensing SNR, the dominant projected ST responses can be approximately captured by the retained basis $\widehat{\mathbf U}$. Third, the BS combines these sensing-derived responses with the quasi-static responses provided by the VOM to construct the representation matrix
	\begin{equation}
		\mathbf B
		=
		\bigl[
		\mathbf a_{\rm LoS}(\mathbf u),
		\mathbf A_{\rm c}(\mathbf u),
		\widehat{\mathbf U}
		\bigr]
		\in\mathbb C^{N\times d},
		\label{eq:representation_matrix}
	\end{equation}
	where $d=\chi_{\rm LoS}(\mathbf u)+J+r$, and the LoS column is omitted when $\chi_{\rm LoS}(\mathbf u)=0$. The instantaneous downlink channel is then approximately represented as
	\begin{equation}
		\mathbf h(\mathbf u)
		\approx
		\mathbf B\boldsymbol\theta,
		\label{eq:reduced_channel_representation}
	\end{equation}
	where the entries of $\boldsymbol\theta\in\mathbb C^d$ follow the column order of $\mathbf B$. When the LoS path is visible, the first entry weights its direct LoS response and has a nominal value of one. The $J$ entries associated with $\mathbf A_{\rm c}(\mathbf u)$ are the instantaneous effective gains $\beta_j^{\rm VO}(\mathbf u)$ of the mapped virtual objects, $j=1,\ldots,J$. Each gain weights a virtual-object response representing a group of static paths with physical gains $\beta(\mathbf u,\mathbf s)$ in \eqref{eq:downlink_channel}. Its estimate from the UE feedback is the corresponding entry $\widehat{\beta}_j^{\rm VO}(\mathbf u)$ of $\widehat{\boldsymbol\theta}$. The final $r$ entries weight the columns of $\widehat{\mathbf U}$ and jointly represent the extended-ST contribution. The LoS and VOM responses retain their physical array-response scales, while the columns of $\widehat{\mathbf U}$ have unit norm. These columns are concatenated with their respective scales preserved. The resulting representation requires estimating only $d\ll N$ coefficients from the UE feedback.
	
	To account for the different contribution powers and column energies in $\mathbf B$, the BS assigns a separate regularization scale to each coefficient based on the VOM contribution powers and the received pilot energy. Under the non-saturating additive quantization-noise approximation, the effective feedback noise is modeled as white with variance $\sigma^2=\sigma_{\rm c}^{2}+\sigma_{\rm q}^{2}$, where $\sigma_{\rm q}^{2}\approx\Delta^2/6$ for separate real and imaginary quantizers with step size $\Delta$ \cite{gray1998quantization}. The VOM-based power prediction for the selected quasi-static components is
	\begin{equation}
		\overline P_{\rm c}(\mathbf u)
		=
		\chi_{\rm LoS}(\mathbf u)
		\|\mathbf a(\mathbf u)\|_2^2
		+
		\sum\nolimits_{j=1}^{J}
		\widehat p_{g_j}(\mathbf u),
		\label{eq:vom_predicted_power}
	\end{equation}
	which sums the contribution powers associated with the LoS and selected virtual-object responses. The total channel power is estimated separately from the quantized pilot feedback. For independent zero-mean pilot entries with variance $P_{\rm p}/N$, the expected received signal energy is proportional to the channel power with factor $T_{\rm p}P_{\rm p}/N$. Subtracting the effective noise contribution therefore gives the nonnegative estimate
	\begin{equation}
		\widehat P_{\rm h}
		=
		\Bigl[
		\frac{N}{T_{\rm p}P_{\rm p}}
		\bigl(
		\|\widehat{\mathbf y}\|_2^2
		-
		T_{\rm p}\sigma^2
		\bigr)
		\Bigr]_+.
		\label{eq:pilot_power_estimate}
	\end{equation}
	The BS computes the following residual power budget for the sensing-derived components:
	\begin{equation}
		\widehat P_{\rm res}
		=
		\max\bigl\{
		\widehat P_{\rm h}-\overline P_{\rm c}(\mathbf u),
		\varepsilon_{\rm res}\overline P_{\rm c}(\mathbf u)
		\bigr\},
		\label{eq:residual_power_budget}
	\end{equation}
	where $\varepsilon_{\rm res}=0.01$ provides a small floor proportional to the VOM-based power prediction. This floor prevents the regularization scales of the sensing-derived coefficients from vanishing when the predicted quasi-static power exceeds the pilot-based estimate. Note that $\widehat P_{\rm res}$ serves as a regularization budget rather than an exact estimate of the ST power, since the difference between the two power quantities also reflects VOM mismatch and coherent cross terms between channel components.
	
	Using these power quantities, the BS constructs the diagonal scale matrix $\boldsymbol\Psi=\operatorname{diag}(\psi_1,\ldots,\psi_d)$. Each scale is chosen such that its product with the corresponding column energy equals the assigned contribution power. Accordingly,
	\begin{equation}
		\psi_i
		=
		\begin{cases}
			1,
			& \text{LoS response},\\[2mm]
			\dfrac{\widehat p_{g_j}(\mathbf u)}
			{\|[\mathbf A_{\rm c}(\mathbf u)]_{:,j}\|_2^2},
			& \text{VOM response }j,\\[3mm]
			\dfrac{\widehat P_{\rm res}}{r},
			& \text{sensing direction},
		\end{cases}
		\label{eq:prior_variances}
	\end{equation}
	where the last case applies only when $r>0$. The LoS scale is consistent with its nominal unit coefficient, although the coefficient itself is still estimated from the feedback. For each VOM response, dividing its queried contribution power by its column energy gives the corresponding coefficient scale. Since the sensing-derived columns have unit norm, their scales are obtained by equally distributing $\widehat P_{\rm res}$ among the $r$ retained directions. 
	\begin{figure*}[!t]
		\centering
		\includegraphics[width=0.90\textwidth]{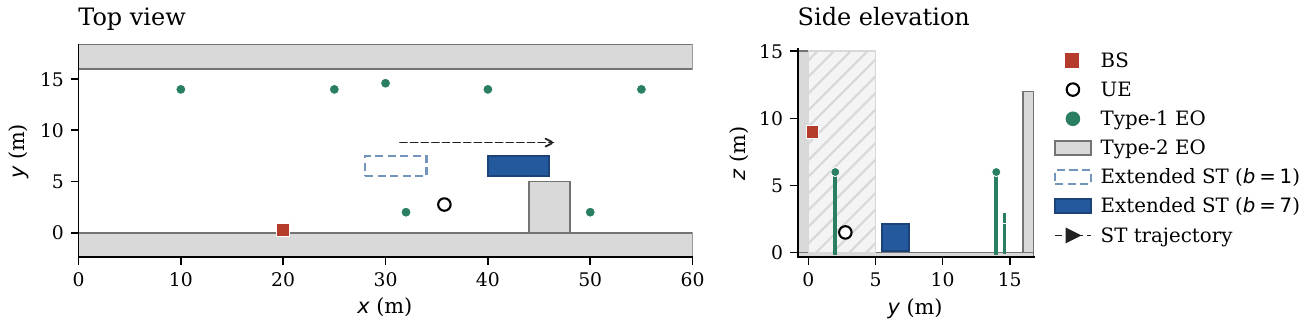}
		\caption{Top view (left) and side elevation (right) of the simulated street-canyon scenario. The dashed and solid blue rectangles indicate two representative positions of the extended ST, while the dashed arrow denotes its direction of motion.}
		\label{fig:scenegeometry}
	\end{figure*}

	Finally, the BS uses the UE's quantized pilot feedback to estimate $\boldsymbol\theta$ by solving the weighted regularized least-squares problem
	\begin{equation}
		\widehat{\boldsymbol\theta}
		=
		\underset{\boldsymbol\theta\in\mathbb C^d}{\arg\min}
		\;
		\|\widehat{\mathbf y}
		-\mathbf Z^{T}\mathbf B\boldsymbol\theta\|_2^2
		+
		\sigma^2
		\boldsymbol\theta^{H}\boldsymbol\Psi^{-1}\boldsymbol\theta.
		\label{eq:feedback_channel_reconstruction}
	\end{equation}
	For strictly positive regularization scales and $\sigma^2>0$, the solution is
	\begin{equation}
		\begin{aligned}
			\widehat{\boldsymbol\theta}
			={}&
			\bigl(
			\mathbf B^{H}\mathbf Z^{*}\mathbf Z^{T}\mathbf B
			+
			\sigma^2\boldsymbol\Psi^{-1}
			\bigr)^{-1}
			\mathbf B^{H}\mathbf Z^{*}\widehat{\mathbf y}.
		\end{aligned}
		\label{eq:feedback_channel_reconstruction_solution}
	\end{equation}
	The downlink channel is then reconstructed as
	\begin{equation}
		\widehat{\mathbf h}(\mathbf u)
		=
		\mathbf B\widehat{\boldsymbol\theta},
		\label{eq:joint_channel_estimate}
	\end{equation}
	and the reconstructed channel is adopted for beamforming during the remaining $T-T_{\rm p}$ symbol intervals of the coherence block.
	
	To examine the estimation accuracy, note that $\widehat{\mathbf h}(\mathbf u)$ lies in the column space of $\mathbf B$, whose orthogonal projector is $\mathbf B\mathbf B^\dagger$. The reconstruction error can therefore be decomposed as
	\begin{equation}
		\begin{aligned}
			\|\widehat{\mathbf h}(\mathbf u)
			-\mathbf h(\mathbf u)\|_2^2
			={}&
			\|(\mathbf I_N-\mathbf B\mathbf B^\dagger)
			\mathbf h(\mathbf u)\|_2^2\\
			&+
			\|\mathbf B(
			\widehat{\boldsymbol\theta}
			-\mathbf B^\dagger\mathbf h(\mathbf u))
			\|_2^2.
		\end{aligned}
		\label{eq:error_decomposition}
	\end{equation}
	The first term is the representation error and gives the minimum reconstruction error attainable within the column space of $\mathbf B$. It depends on the queried virtual-object coordinates, the retained sensing directions, and the ST components affected by background suppression. In particular, the fraction of an ST response $\mathbf a(\mathbf s)$ removed by the background projection is $\|\mathbf Q_{\rm bg}^{H}\mathbf a(\mathbf s)\|_2^2/\|\mathbf a(\mathbf s)\|_2^2$. This loss is governed by the similarity between the ST and background array responses, which depends jointly on their angular and range separation \cite{cui9693928}. The second term is the estimation error within the representation space and depends on the effective feedback noise, pilot length, conditioning of $\mathbf Z^{T}\mathbf B$, and regularization. The training-length requirement is summarized below.
	
	\begin{remark}
		\label{rem:pilot_overhead}
		For a given representation matrix $\mathbf B$, unique identification of the $d$ coefficients requires $\operatorname{rank}(\mathbf Z^{T}\mathbf B)=d$, and hence $T_{\rm p}\geq d$. Compared with estimating an unrestricted $N$-dimensional channel, the proposed representation reduces this dimensional requirement from $N$ to $d\ll N$. For extended STs with $T_{\rm p}\ge J+1$, the retained-dimension cap ensures $T_{\rm p}\ge d$.
	\end{remark}
	
	For extended STs, the columns of $\widehat{\mathbf U}$ in $\mathbf B$ jointly capture the dominant spatial directions of the projected responses from multiple interaction points. In the special case of \emph{point STs}, each target contributes a single array response. Remark~\ref{subsec:point_st_special_case} shows how the BS uses the projected echo to estimate the target locations and construct the corresponding responses.
	
	\begin{remark}
		\label{subsec:point_st_special_case}
		For a known number $M$ of point STs that are resolvable in the projected echo, the BS forms the MUSIC signal subspace from the $q=\max\{M,r\}$ leading left singular vectors of $\widetilde{\mathbf E}$, where $r$ is given by \eqref{eq:st_subspace_dimension}. The BS applies the background projection in \eqref{eq:vom_conditioned_echo} to each candidate array response and normalizes each nonzero result. Using these responses and the $q$-dimensional subspace, it evaluates the MUSIC spectrum \cite{schmidt1986music,wang2023near} and selects the $M$ strongest spatially separated peaks after local refinement. For channel reconstruction, the $M$ unprojected responses $\mathbf a(\widehat{\mathbf s}_m)$ at the estimated locations replace $\widehat{\mathbf U}$ in \eqref{eq:representation_matrix}, so the BS estimates one complex coefficient per target from the UE feedback. Assigning each target an equal share of $\widehat P_{\rm res}$ gives its coefficient the scale $\widehat P_{\rm res}/(M\|\mathbf a(\widehat{\mathbf s}_m)\|_2^2)$ in \eqref{eq:feedback_channel_reconstruction}.
	\end{remark}
	
	\setlength{\textfloatsep}{8pt plus 1pt minus 1pt}
	\setlength{\floatsep}{8pt plus 1pt minus 1pt}
	\setlength{\dbltextfloatsep}{8pt plus 1pt minus 1pt}
	\setlength{\dblfloatsep}{8pt plus 1pt minus 1pt}
	\section{Simulation Results}\label{sec:simulation}

	\begin{table*}[!t]
		\centering
		\caption{Simulation Parameters}
		\label{tab:simulation_parameters}
		\fontsize{7.5}{8.1}\selectfont
		\renewcommand{\arraystretch}{0.98}
		\setlength{\tabcolsep}{4pt}
		\begin{tabularx}{\textwidth}{
				|>{\hsize=1.30\hsize\raggedright\arraybackslash}X
				|>{\hsize=0.70\hsize\centering\arraybackslash}X
				|>{\hsize=1.25\hsize\raggedright\arraybackslash}X
				|>{\hsize=0.75\hsize\centering\arraybackslash}X|
			}
			\hline
			Parameter & Value & Parameter & Value \\
			\hline
			Street dimensions & $60\times16$~m
			& Concrete relative permittivity & $5.24$ \\
			\hline
			Carrier frequency & $7$~GHz
			& Concrete conductivity & $0.2117$~S/m \\
			\hline
			BS Tx/Rx array size & $32\times32$ each
			& Metal relative permittivity & $1$ \\
			\hline
			Antenna spacing & $\lambda/2$
			& Metal conductivity & $10^{7}$~S/m \\
			\hline
			BS reference point, $\mathbf q_0$ & $[20,0.3,9]^T$~m
			& Type-1 EO scattering coefficient & $0.7$ \\
			\hline
			UE position, $\mathbf u$ & $[35.75,2.75,1.5]^T$~m
			& Type-2 EO scattering coefficient & $0$ \\
			\hline
			Extended-ST dimensions & $6\times2\times2$~m
			& Extended-ST scattering coefficient & $0.9$ \\
			\hline
			Queried virtual objects, $(J,K)$ & $(6,12)$
			& Diffuse-scattering pattern & Backscattering \\
			\hline
			Default pilot length, $T_{\rm p}$ & $64$
			& Scattering-pattern exponents & $\alpha_{\rm r}=20$, $\alpha_{\rm i}=30$ \\
			\hline
			Downlink pilot / sensing SNR & $20$ / $20$~dB
			& \multirow{2}{*}{Scattering-pattern mixing parameter} & \multirow{2}{*}{$0.5$} \\
			\cline{1-2}
			Downlink data SNR, $\rho_{\rm d}$ & $20$~dB & & \\
			\hline
			Quantization bits per real component, $b_{\rm q}$ & $6$
			& Energy-coverage threshold, $\eta$ & $0.95$ \\
			\hline
			Quantization range in Fig.~\ref{fig:nmsevsfeedbackbits} & $[-A,A]$
			& Quantizer half-range, $A$ & $4.10{\times}10^{-4}$ \\
			\hline
			Point-ST 1 position & $[23,3,1.2]^T$~m
			& Point-ST 2 position & $[26,5,1.2]^T$~m \\
			\hline
			Point-ST 3 position & $[29,3.5,1.2]^T$~m
			& Per-target radar cross section & $4$, $12$, $36$~m$^2$ \\
			\hline
		\end{tabularx}
	\end{table*}
	
	In this section, we evaluate the performance of the proposed joint VOM- and sensing-assisted near-field channel estimation method. To capture site-specific propagation characteristics, we conduct simulations based on ray-tracing data generated by Sionna RT \cite{sionna} for the three-dimensional street-canyon scenario shown in Fig.~\ref{fig:scenegeometry}. The lamp posts and traffic sign are modeled as metallic Type-1 EOs, whereas the building facades and ground are modeled as concrete Type-2 EOs. The extended ST is a metallic van whose center is located at $[31+2(b-1),6.5,1.1]^T$~m in block $b\in\{1,\ldots,9\}$. Unless otherwise specified, the experiments adopt the ST position corresponding to $b=7$. The communication and sensing channels are synthesized from the ray-traced propagation-path parameters, while the VOM is constructed offline from the static scene without the ST. The proposed method is compared with the following benchmarks, where VOM-only and Sensing-only employ the same weighted regularized reconstruction procedure as the proposed method:
	\begin{figure}[!t]
		\centering
		\includegraphics[width=0.68\linewidth,trim=0 18bp 0 8bp,clip]{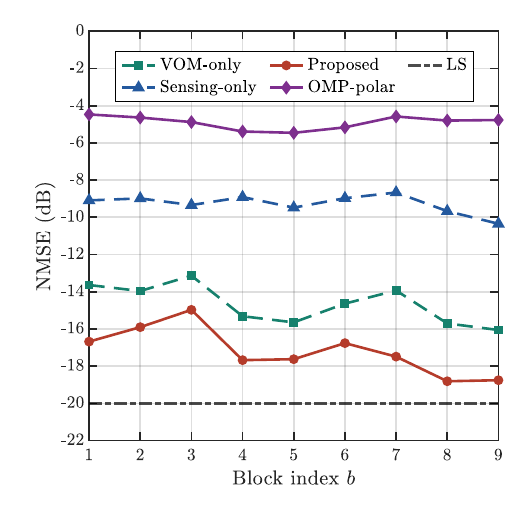}
		\caption{Channel estimation NMSE along the extended-ST trajectory.}
		\label{fig:nmsevsblockvanloscubetp64weighted1000b14b22}
	\end{figure}
	\begin{itemize}
		
		\item \textbf{VOM-only}: Constructs the channel representation from the visible LoS response and the queried communication VOM responses, without using the sensing echo.
		\item \textbf{Sensing-only}: Constructs the channel representation from the visible LoS response and the dominant left singular vectors of the raw sensing echo, without using the VOM or performing background projection.
		\item \textbf{OMP-polar}: Applies orthogonal matching pursuit \cite{tropp2007omp} to the quantized pilot feedback over a polar-domain response dictionary \cite{cui9693928}, without using the VOM or sensing echo.
		\item \textbf{LS-full} (LS in the figures): Provides an ideal full-dimensional least-squares reference using $T_{\rm p}=N=1024$ orthogonal pilots and unquantized feedback. Its NMSE equals the inverse downlink pilot SNR.
	\end{itemize}
	
	The simulation parameters are summarized in Table~\ref{tab:simulation_parameters}.
	
	Fig.~\ref{fig:nmsevsblockvanloscubetp64weighted1000b14b22} compares the channel estimation performance along the extended-ST trajectory, while keeping the UE position and the static VOM unchanged. Here, the estimation accuracy is measured by $\mathrm{NMSE}=\mathbb{E}\{\|\widehat{\mathbf h}-\mathbf h\|_2^2/\|\mathbf h\|_2^2\}$ and reported in dB. The NMSE exhibits non-monotonic variations, since ST motion changes both the path gains and spatial responses of the associated propagation paths. Despite these variations, the proposed method achieves the lowest NMSE among the four schemes using 64 pilot symbols in every block, although its gain over VOM-only depends on the ST position. This highlights the role of sensing in adapting the channel representation to the changing propagation environment: the quasi-static responses supplied by the VOM are reused across blocks, while the ST-related spatial directions are updated from the corresponding sensing echo. The resulting performance advantage is therefore maintained across the considered ST positions without rebuilding the VOM.
	
	\begin{figure}[!t]
		\centering
		\includegraphics[width=0.68\linewidth,trim=0 15bp 0 11bp,clip]{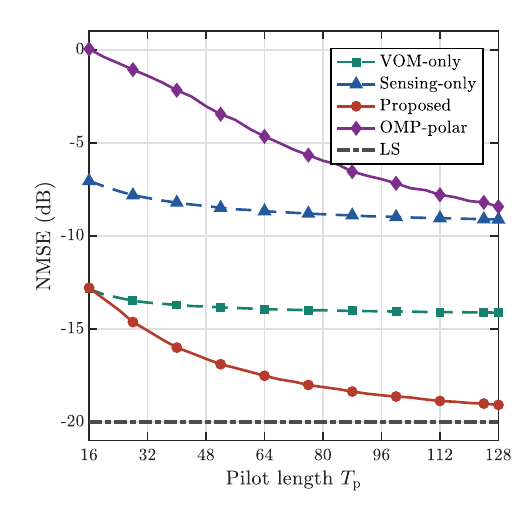}
		\caption{Channel estimation NMSE versus pilot length $T_{\rm p}$ for different approaches, with both the downlink pilot SNR and sensing SNR set to $20$~dB.}
		\label{fig:nmsevstpvanloscubeb20withomp}
	\end{figure}
	Fig.~\ref{fig:nmsevstpvanloscubeb20withomp} illustrates the effect of pilot length $T_{\rm p}$ on channel estimation performance. With short pilot sequences, the proposed method and VOM-only achieve comparable NMSE, while the advantage of the proposed method becomes more pronounced as $T_{\rm p}$ increases. This is because a longer training sequence not only improves coefficient estimation but also provides more sensing observations and relaxes the retained-dimension cap, enabling a more accurate representation of the ST-induced channel component. By contrast, VOM-only and Sensing-only gradually approach error floors, as their representation errors become the dominant limitation once the coefficient estimation error is reduced. OMP-polar also improves with increasing $T_{\rm p}$, but remains less accurate than the proposed method over the considered range, owing to the additional task of identifying the propagation support from pilot feedback without VOM or sensing information. Furthermore, the proposed method approaches the ideal LS-full reference at larger pilot lengths, while requiring substantially fewer pilot symbols than full-dimensional channel estimation.\par
	
	\begin{figure}[!t]
		\centering
		\includegraphics[width=0.68\linewidth,trim=0 16bp 0 8bp,clip]{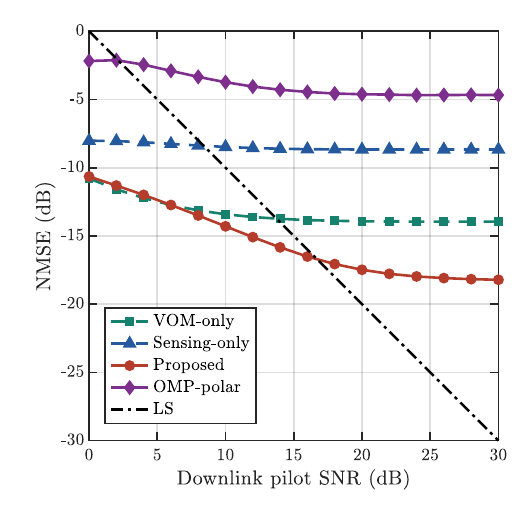}
		\caption{Channel estimation NMSE versus downlink pilot SNR at a sensing SNR of $20$~dB.}
		\label{fig:nmsevspilotsnrvanloscubeb20tp64s20step2paired5000}
	\end{figure}
	Fig.~\ref{fig:nmsevspilotsnrvanloscubeb20tp64s20step2paired5000} illustrates the impact of the downlink pilot SNR on channel estimation performance. It can be observed that the proposed method achieves progressively lower NMSE as the pilot SNR increases, with a widening performance gap relative to VOM-only at higher pilot SNRs. This is because reducing the noise in the UE's pilot observations enables more accurate coefficient estimation, making the benefit of the sensing-enhanced channel representation more pronounced. The VOM-only and Sensing-only curves gradually level off, as improving the pilot SNR alone cannot eliminate the mismatch in their channel representations. At a downlink pilot SNR of $20$~dB, OMP-polar and the proposed method achieve NMSEs of $-4.6$ and $-17.5$~dB, respectively, with the same 64 pilots and quantized feedback. At low pilot SNRs, estimating all $N$ channel coefficients makes LS-full more sensitive to pilot noise than the proposed method, which estimates only the coefficients in the VOM- and sensing-based subspace. As the pilot SNR increases, the NMSE of LS-full continues to decrease and eventually falls below that of the proposed method because its full-dimensional estimate with unquantized feedback is limited only by receiver noise.
	
	\begin{figure}[!t]
		\centering
		\includegraphics[width=0.68\linewidth,trim=0 16bp 0 10bp,clip]{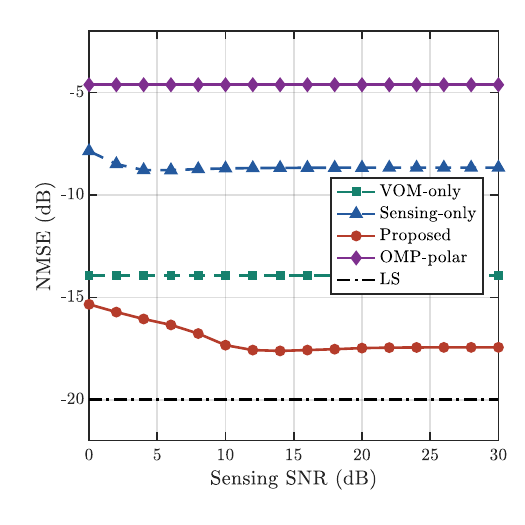}
		\caption{Channel estimation NMSE versus sensing SNR at a downlink pilot SNR of $20$~dB.}
		\label{fig:nmsevssensingsnrvanloscubeb20tp64c20step2paired5000}
	\end{figure}
	Fig.~\ref{fig:nmsevssensingsnrvanloscubeb20tp64c20step2paired5000} illustrates the effect of sensing SNR on channel estimation performance. The NMSE of the proposed method initially decreases as the sensing SNR increases, as cleaner sensing observations enable more accurate extraction of ST-related spatial directions after background suppression. However, further increasing the sensing SNR provides limited improvement, as the representation mismatch and the coefficient estimation error from the noisy, quantized pilot feedback remain. VOM-only, OMP-polar, and ideal LS-full are independent of sensing SNR because they do not use the sensing echoes. Meanwhile, Sensing-only exhibits limited sensitivity to the sensing SNR, since reducing the echo noise does not resolve the mismatch between the dominant raw-echo directions and the propagation responses relevant to the UE.
	
	\begin{figure}[!t]
		\centering
		\includegraphics[width=0.68\linewidth,trim=0 16bp 0 8bp,clip]{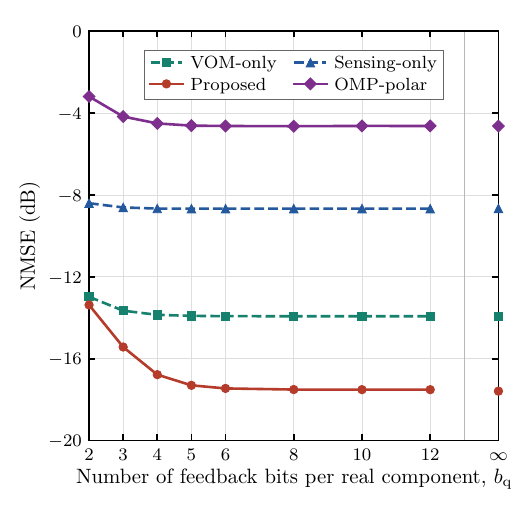}
		\caption{Channel estimation NMSE versus feedback resolution ($\infty$ denotes unquantized feedback).}
		\label{fig:nmsevsfeedbackbits}
	\end{figure}
	Fig.~\ref{fig:nmsevsfeedbackbits} illustrates the effect of the number of quantization bits $b_{\rm q}$ on channel estimation performance, with unquantized feedback serving as the reference. The proposed method exhibits a noticeable performance degradation with coarse quantization, but approaches the unquantized reference as $b_{\rm q}$ increases. This is because finer quantization reduces the distortion in the UE's pilot observations, enabling more accurate estimation of the instantaneous coefficients associated with the virtual objects and the STs. At higher feedback resolutions, the NMSE gradually levels off, as the pilot noise and the mismatch in the channel representation become the dominant sources of error.
	
	\begin{figure}[!t]
		\centering
		\includegraphics[width=0.68\linewidth,trim=0 12bp 0 8bp,clip]{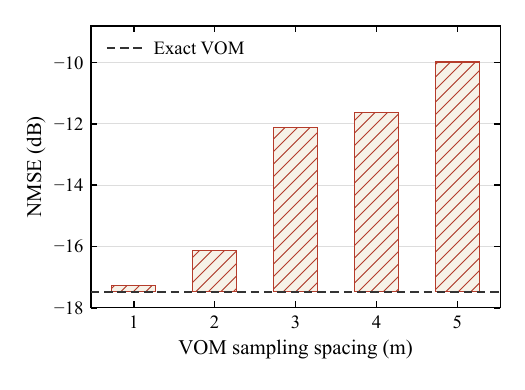}
		\caption{Channel estimation NMSE versus VOM sampling spacing for the proposed method. Each bar extends from the exact-VOM baseline (dashed line) to the NMSE at the indicated spacing.}
		\label{fig:vomsupportdiagnostic}
	\end{figure}
	Fig.~\ref{fig:vomsupportdiagnostic} examines the sensitivity of the proposed method to the VOM sampling spacing, with the exact-VOM case serving as the reference. It can be observed that the performance loss is small for fine sampling but becomes more pronounced as the spacing increases. This can be explained by the fact that coarser sampling introduces larger errors in the queried propagation geometry, leading to mismatched array responses in the channel representation. Consequently, the accuracy of the VOM information directly affects the channel reconstruction performance.
	\par
	
	\begin{figure}[!t]
		\centering
		\includegraphics[width=0.72\linewidth,trim=0 7bp 0 2bp,clip]{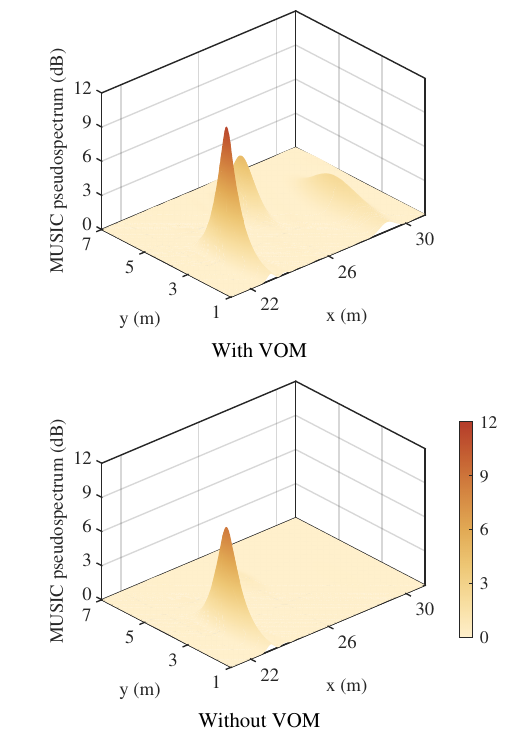}
		\caption{MUSIC pseudospectra with and without VOM-assisted background suppression in the point-ST scenario with $T_{\rm p}=16$. Both panels use a common dB scale without peak normalization.}
		\label{fig:pointstmusiccomparison3dtp16}
	\end{figure}
	Fig.~\ref{fig:pointstmusiccomparison3dtp16} compares the MUSIC spectra with and without VOM-assisted background suppression. It can be observed that the peaks associated with the point STs become more distinct after background suppression. Without this preprocessing, strong echoes from the static EOs occupy the dominant signal subspace and obscure the ST-related responses. By exploiting the background geometry stored in the sensing VOM, the proposed method suppresses these contributions before extracting the signal subspace, thereby facilitating the identification of the ST locations. These locations are subsequently used to construct physical array responses for channel reconstruction, allowing the point-ST structure to be incorporated explicitly into the estimation.
	
	\begin{figure}[!t]
		\centering
		\captionsetup[subfloat]{labelfont=rm}
		\hspace*{0.15868\columnwidth}%
		\subfloat[\label{fig:netrate_rcs12}]{%
			\makebox[0.41322\columnwidth][r]{%
				\includegraphics[width=0.57190\columnwidth]{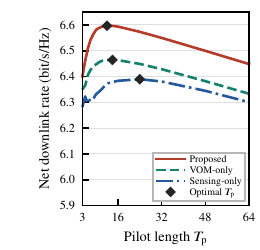}}}%
		\hfill
		\subfloat[\label{fig:netrate_rcs36}]{%
			\includegraphics[width=0.41818\columnwidth]{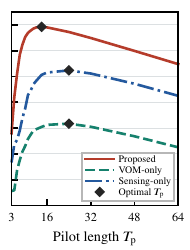}}
		\caption{Net downlink rate versus pilot length $T_{\rm p}$ for per-target radar cross sections of (a) $12$~m$^2$ and (b) $36$~m$^2$. Filled diamonds mark the highest sampled rate for each method.}
		\label{fig:pointstnetratevstpt1024}
	\end{figure}
	Fig.~\ref{fig:pointstnetratevstpt1024} compares the net downlink rates of different approaches in the point-ST scenario with a coherence-block length of $T=2048$ symbol intervals. With maximum-ratio transmission based on the estimated channel, the net rate is given by $R_{\rm net}=(1-T_{\rm p}/T)\mathbb E\{\log_2(1+\rho_{\rm d}|\mathbf h^{H}\widehat{\mathbf h}|^2/(\|\mathbf h\|_2^2\|\widehat{\mathbf h}\|_2^2))\}$. Here, $\rho_{\rm d}$ denotes the received downlink data SNR under perfect beam alignment. In both cases, the net rate of the proposed method initially increases with the pilot length, as additional pilot observations improve beam alignment. With longer pilot sequences, the improvement in beam alignment becomes too small to offset the loss of data symbols, and the net rate decreases. The relative performance of the two benchmarks depends on the target radar cross section. In Fig.~\ref{fig:pointstnetratevstpt1024}\subref{fig:netrate_rcs12}, the quasi-static paths captured by the VOM provide a more accurate beamforming direction, and VOM-only outperforms Sensing-only. In Fig.~\ref{fig:pointstnetratevstpt1024}\subref{fig:netrate_rcs36}, the point-ST paths contribute more strongly to the downlink channel, and Sensing-only achieves a higher rate than VOM-only. By combining the quasi-static paths with the responses of the sensed targets, the proposed method achieves the highest net rate in both cases over the pilot lengths considered.\par
	
	\section{Conclusion}\label{sec:conclusion}
	In this paper, we proposed a joint CKM- and sensing-assisted near-field channel estimation framework for FDD XL-MIMO systems. Specifically, we developed a VOM representation with offline construction and location-based query procedures to provide reusable geometric and power information about quasi-static propagation. By exploiting the VOM for both communication-channel representation and sensing-background suppression, the proposed method incorporates the spatial structure of extended STs extracted from the processed echo and recovers the instantaneous channel coefficients from quantized pilot feedback through power-informed regularization. For point STs, we further developed a projected-MUSIC-based extension that accounts for the background suppression during localization and constructs physical near-field responses for channel reconstruction. Sionna RT-based simulations demonstrated improved channel estimation accuracy over the considered benchmarks and adaptation to ST motion without rebuilding the static VOM. In the point-ST simulations, VOM-assisted background suppression made the MUSIC peaks clearer, and the proposed method achieved the highest net downlink rate. These results highlight the complementary roles of reusable environmental knowledge and current sensing observations in reducing the channel acquisition burden of near-field systems. Future work could use agent-assisted wireless optimization~\cite{guo2026warajournal,guo2026agentic} to select the pilot length and feedback resolution for each propagation environment. The resulting choices could be evaluated across ray-traced scenes using the independent validation approach in~\cite{guo2026trustworthy}.
	
	\bibliographystyle{IEEEtran}
	\bibliography{ref}
	
\end{document}